\documentclass[twocolumn]{pasj02}

\jyear{2026}
\Received{2026/9/24}
\Accepted{2026/12/18}
\Published{$\langle$publication date$\rangle$}
\usepackage[switch,mathlines]{lineno}

\usepackage{url}
\usepackage{comment}
\usepackage{multirow}
\usepackage{graphicx}	% Including figure files
\usepackage{amsmath}	% Advanced maths commands

\begin{document}
 \def\/{\over}\def\kms{km s$^{-1}$}   \def\Hcc{ H cm$^{-3}$ }  
 \def\be{\begin{equation}} 
 \def\ee{\end{equation}}
 \def\kms{km s$^{-1}$} \def\Kkms{K \kms }  \def\Ico{I_{\rm CO}} 
\def\mH{m_{\rm H}}  \def\Htwo{H$_2$ }  
\def\({\left(} \def\){\right)} \def\[{\left[} \def\]{\right]}    
 \def\Hsqcm{ H cm$^{-2}$ }  \def\K{{\rm K}} \def\pc{{\rm pc} } 
 \def\hcc{{\rm H \ cm^{-3}}}
\def\Tmb{T_{\rm mb}} \def\Tex{T_{\rm ex}} \def\Tx{T_{\rm ex}} 
\def\Tbg{T_{\rm bg}}\def\Tb{T_{\rm B}}

\def\scx{\rm SCD_{\rm 12X}} 
\def\scl{\rm SCD_{\rm 13L} }
\def\scdx{$SCD_{12X}$} \def\scdl{$SCD_{\rm 13L}$ }
\def\red{\textcolor{red}} 
\def\sof{\textcolor{magenta}} 
\def\white{\textcolor{white}}
\def\kms{km s$^{-1}$\ }
\def\Xgeneral{X_{\rm CO}} 
\def\Xg{\Xgeneral}
\def\xcounit{$\rm{H_2\ cm^{-2}\ (K\ km\ s^{-1})^{-1}}$ }
\def\xtwenty{\times 10^{20}}
\everymath{\displaystyle}
\def\sof{\textcolor{blue}} 

\title{The effective CO-to-H$_2$ conversion factor in the inner disk of the Milky Way derived using $^{12}$CO and $^{13}$CO line emissions}

\author{
 Mikito \textsc{Kohno}\altaffilmark{1,2,3}\altemailmark,\orcid{0000-0003-1487-5417} \email{kohno.ncsmp@gmail.com} \email{mikito.kohno@gmail.com}
and Yoshiaki \textsc{Sofue}\altaffilmark{4}\orcid{0000-0002-4268-6499}
}
\altaffiltext{1}{Curatorial division, Nagoya City Science Museum, 2-17-1 Sakae, Naka-ku, Nagoya, Aichi 460-0008, Japan}
\altaffiltext{2}{Department of Physics, Graduate School of Science, Nagoya University, Furo-cho, Chikusa-ku, Nagoya, Aichi 464-8602, Japan}
\altaffiltext{3}{Graduate School of Science, Nagoya City University, Yamanohata 1, Mizuho-cho, Mizuho-ku, Nagoya, 467-8501, Aichi, Japan}
\altaffiltext{4}{Institute of
Astronomy, The University of Tokyo, 2-21-1 Osawa, Mitaka, Tokyo 181-0015, Japan}

%\email{kohno.ncsmp@gmail.com}


\maketitle

\begin{abstract}
%aim
We investigate the properties of the effective CO-to-H$_2$ conversion factor ($X_{\rm CO,eff}$) in longitude-velocity space in the inner Galactic disk based on the $^{12}$CO and $^{13}$CO $J$~=~1--0 intensities obtained with the Nobeyama 45-m and Mopra 22-m telescopes.
 Here, $X_{\rm CO,eff}={\rm SCD_{13L}}/T_{\rm B} {\rm(^{12}CO)}$, where ${\rm SCD_{13L}}$ is defined as the H$_2$ spectral column density per {unit velocity} derived from the $^{13}$CO brightness temperature. $T_{\rm B} {\rm(^{12}CO)}$ is the $^{12}$CO $J$~=~1--0 brightness temperature.
%results
Our analysis reveals that $X_{\rm CO,eff}$ exhibits substantial scatter with the excitation temperature ($T_{\rm ex}$), while showing a positive correlation with the {$^{13}$CO} optical depth ($\tau_{\rm 13}$).
$X_{\rm CO,eff}$ varies over a range of $\sim 3\times 10^{19}$ to $\sim 3\times 10^{20}\ {\rm [H_2\ cm^{-2}\ (K\ km\ s^{-1})^{-1}]}$.
The median, $^{12}$CO-intensity-weighted mean, and standard deviation of ${X_{\rm CO,eff}}$ in the inner Galactic disk are ${6.40 \times 10^{19}, 8.05 \times 10^{19}}, {\rm and }\ {3.71 \times 10^{19}} \ {\rm [H_2\ cm^{-2}\ (K\ km\ s^{-1})^{-1}]}$, respectively. 
Our results indicate that adopting a constant $X_{\rm CO}$ factor in molecular clouds might not accurately represent the molecular gas column density throughout a molecular cloud.
\end{abstract}
%\pagewiselinenumbers

\section{Introduction} 
\label{sec:1}
Molecular hydrogen (H$_2$) is the most abundant molecular species in the interstellar medium (ISM). However, it is difficult to observe directly because it lacks a permanent electric dipole moment.
Thus, we often observe carbon monoxide (CO) via rotational transitions at millimeter wavelengths and {convert} the CO integrated intensity into an H$_2$ column density using the CO-to-H$_2$ conversion factor (hereafter, the $X_{\rm CO}$ factor). 
The $X_{\rm CO}$ factor is given by
\begin{equation}
X_{\rm CO} = {N({\rm H_2}) \over I_{\rm ^{12}CO}} \ {\rm [H_2\ cm^{-2}\ (K\ km\ s^{-1})^{-1}]},
\label{XCO}
\end{equation}
where $I_{\rm ^{12}CO}$ and $N({\rm H_2})$ are the $^{12}$CO $J$~=~1--0 integrated intensity and the H$_2$ column density \citep{2013ARA&A..51..207B}.

The $X_{\rm CO}$ factor has been derived by different methods using virial masses, dust extinction, dust emission, X-ray absorption, and gamma-ray radiation (e.g.,\cite{1986A&A...154...25B,1987ApJS...63..821S,1987ApJ...319..730S,2001ApJ...547..792D,2010A&A...518A..45L,2011ApJ...737...12L,2011A&A...536A..19P,2013ApJ...777....5S,2014ApJ...784...80L,2016PASJ...68L...8S,2017A&A...601A..78R,2017ApJ...838..132O,2019ApJ...878..131H,2023ApJ...949...63O}). 
The most widely adopted value in the Milky Way disk is $X_{\rm CO} = 2.0 \times 10^{20}\ [{\rm H_2\ cm^{-2}\ (K\ km\ s^{-1})^{-1}}]$, with an uncertainty of $\pm 30\%$ \citep{2013ARA&A..51..207B}.

%Recently, Sofue \& Kohno (2020, hereafter: Paper I) and Kohno \& Sofue (2024a, 2024b, hereafter: Paper II, Paper III) investigated the spatial variations of the $\Xgeneral$ factor in the Galactic giant molecular clouds (GMCs) and Central molecular zone (CMZ) of the Milky Way. These papers presented the high-resolution ($\sim 15\arcsec$) $\Xgeneral$ maps and longitude-velocity diagrams (LVDs) using CO isotopologues obtained by the Nobeyama 45 m telescope \citep{2017PASJ...69...78U,2019PASJ...71S...2T,2019PASJ...71S..19T}.

Because of its high intensity and widespread use, $^{12}$CO is well suited for studies on giant molecular cloud (GMC) scales ($\sim$ 100 pc), such as estimating the total mass of molecular clouds. 
However, $^{12}$CO becomes optically thick within dense molecular clouds on smaller scales ($\sim 10$ pc), making it less suitable for studying their internal structures. 
In this regard, $^{13}$CO, which is generally more optically thin, provides a more suitable tracer for investigating the internal structures of molecular clouds.
Recent sensitive observations with single-dish radio telescopes have provided sufficiently high-quality $^{12}$CO and $^{13}$CO data to enable such studies \citep{2017PASJ...69...78U,2023PASA...40...47C}. {The $^{13}$CO emission is one of the methods used to derive $N({\rm H_2})$ in the equation (\ref{XCO}), and these high-quality data are useful to investigate the properties of the $X_{\rm CO}$ factor. }
%In this paper, we present a method for deriving the $X_{\rm CO}$ factor (hereafter $X_{\rm CO,eff}$) applicable within molecular clouds, using the H$_2$ column density derived from $^{13}$CO line data, and investigate its properties.

{\citet{2020MNRAS.497.1851S} analyzed the giant molecular cloud complexes M16 (\cite{2007ApJ...666..321I,2020MNRAS.492.5966S,2021PASJ...73S.285N}) and W43 (\cite{2011A&A...529A..41N,2019PASJ...71S...1S,2021PASJ...73S.129K}) in the Galactic plane using FUGIN CO survey data. They reported that the molecular hydrogen column densities derived from the $^{12}$CO integrated intensity using the {conventional methods for deriving $X_{\rm CO}$} are underestimated, particularly in locally dense regions traced by $^{13}$CO emission. This result suggests that the {conventional methods for deriving $X_{\rm CO}$ are} not necessarily constant within individual molecular clouds (see Section 3 of \cite{2020MNRAS.497.1851S}).}

{Motivated by these findings, we introduce an effective CO-to-H$_2$ conversion factor (hereafter $X_{\rm CO,eff}$), defined as}
\begin{align}
{X_{\rm CO,eff} =  {{\rm SCD}_{\rm 13L} \over T_{\rm B}(^{12}{\rm CO})}\ \ 
{\rm [H_2\ cm^{-2} (K\ km\ s^{-1})^{-1}]},}
\label{effXCOintro}
\end{align}
{where SCD$_{\rm 13L}$ is the molecular hydrogen column density per unit velocity derived from $^{13}$CO emission, and $T_{\rm B}(^{12}{\rm CO})$ is the $^{12}$CO brightness temperature. $X_{\rm CO,eff}$ provides the estimation of the effective CO-to-H$_2$ conversion factor in dense regions of molecular clouds traced by the $^{13}$CO emission.}
{We point out that $X_{\rm CO, eff}$ measurements do not capture the opacity effects on $X_{\rm CO}$ from entire molecular clouds because they are obtained per unit velocity. 
Thus, we also present the $^{12}$CO 
intensity-weighted mean $X_{\rm CO, eff}$ expressed as 
\begin{align}
{<X_{\rm CO,eff}>_{\rm 12CO} = {\sum_i {\rm SCD}_{{\rm 13L},i} \over \sum_i\ T_{{\rm B},i}(^{12}{\rm CO})}\ {\rm [H_2\ cm^{-2} (K\ km\ s^{-1})^{-1}]}}.
\label{XCOeffwmean2intro}
\end{align}}
{$\sum_i\ T_{{\rm B},i}(^{12}{\rm CO})$ and $\sum_i\ {\rm SCD}_{{\rm 13L},i}$ is the $^{12}$CO total brightness temperature and total spectral column density within the longitude-velocity diagram (LVD). 
%These calculation results correspond to the $^{12}$CO integrated intensity [$I_{\rm ^{12}CO}$] and H$_2$ column density based on the $^{13}$CO integrated intensity [$N({\rm H_2})_{\rm 13L}$] in equation \ref{XCO}. 
$<X_{\rm CO,eff}>_{\rm 12CO}$ value integrated over the velocity range of the entire observed molecular clouds can be directly compared with the conventional $X_{\rm CO}$ expressions.
%Thus, $<X_{\rm CO,eff}>_{\rm 12CO}$ can be interpreted as the global $X_{\rm CO}$ value integrated over the entire observed clouds. 
In this paper, we investigate the physical properties of $X_{\rm CO,eff}$, its Galactic-scale variations, and the value of $<X_{\rm CO,eff}>_{\rm 12CO}$.}

{In this study, $X_{\rm CO,eff}$ is derived under the assumption of local thermodynamic equilibrium (LTE). However, this assumption might not be strictly valid throughout molecular clouds, potentially introducing uncertainties in the derived excitation temperature $T_{\rm ex}$, optical depth, and $X_{\rm CO,eff}$ values (e.g., \cite{2025AJ....169...18D}). We also discuss the limitations of our analysis arising from the LTE assumption.}
%In this paper, we present an effective $X_{\rm CO}$ factor (hereafter $X_{\rm CO,eff}$) derived from the $^{13}$CO-based H$_2$ column density, and investigate its physical properties and Galactic-scale variations.
%In this paper, we investigate the properties of $X_{\rm CO,eff}$ by comparing the H$_2$ column density derived from $^{13}$CO data under the assumption of local thermodynamic equilibrium (LTE) with the $^{12}$CO line intensity.

%In this paper, we propose a method to derive the CO-to-H$_2$ conversion factor (hereafter $X_{\rm CO,eff}$ by comparing the H_2 column density derived from $^{13}$CO data under the assumption of local thermodynamic equilibrium (LTE) with the $^{12}$CO line intensity. 

%In this paper, we present newly high-resolution distributions of the $\Xgeneral$ factor in longitude-velocity ($l, V_{\rm LSR}$) space across the inner Milky Way using the CO line data from the Nobeyama 45 m and Mopra 22 m radio telescopes.

The remainder of this paper is organized as follows.
Section 2 describes the archival data. Section 3 presents the analysis methods. Section 4 shows the scatter plots of $X_{\rm CO,eff}$ with the excitation temperature and optical depth. Section 5 discusses the radial profiles of $X_{\rm CO,eff}$. Section 6 presents the resulting $X_{\rm CO,eff}$ {LVDs}. Section 7 summarizes the paper.

\section{Data} 
\label{sec:2}
\subsection{Nobeyama 45-m telescope} 
We used the $^{12}$CO {and} $^{13}$CO $J=$1-0 line data obtained by the FOREST Unbiased Galactic plane Imaging survey with the Nobeyama 45 m telescope (FUGIN\footnote{https://nro-fugin.github.io}: \cite{2017PASJ...69...78U,2019PASJ...71S...2T,2023PASJ...75..279F}) and Nobeyama 45 m Local spur CO survey \citep{2022PASJ...74...24K}. 
%{The rest frequencies of $^{12}$CO and $^{13}$CO $J=$1-0 are 115.271 GHz and 110.201 GHz, respectively.}
The front end was the FOur beam REceiver System on the 45-m Telescope (FOREST: \cite{2016SPIE.9914E..1ZM,2019PASJ...71S..17N}), which is the four-beam, side-band separating (2SB), and dual-polarization superconductor-insulator-superconductor (SIS) receiver. 
The observations were {performed} in the on-the-fly mapping mode \citep{2008PASJ...60..445S}.
The backend system was an FX-type spectrometer, SAM45 \citep{Proc..2011,2012PASJ...64...29K}. 
{The half-power beam width (HPBW) of the 45 m telescope is
14\arcsec and 15\arcsec  at 115 GHz and 110 GHz, respectively. The effective resolution convolved with a Bessel $\times$ Gaussian function is 20\arcsec and 21\arcsec for $^{12}$CO and $^{13}$CO $J=$1-0, respectively. %The final two-dimensional longitude-velocity data used in this study have a pixel size of $(l, v) = (30$\arcsec$, 0.65$ \kms) at $\timeform{10D}\le l \le \timeform{50D}$ of FUGIN CO survey and $(l, v) = (10$\arcsec$, 1$ \kms) at $\timeform{50D}\le l \le \timeform{64D}$of the Local spur CO survey. }
{The FUGIN data {are} calibrated from the antenna temperature ($T_A^*$) to the main-beam temperature ($T_{\rm MB}$) by measuring the main-beam efficiency of 0.43 for $^{12}$CO, 0.45 for $^{13}$CO, and C$^{18}$O using standard calibration sources.}
The Local spur CO survey data converted to the main beam temperature observing with the standard source of W 51A \citep{2021PASJ...73S.172F}. 
{Detailed} information on the FUGIN and Local spur CO survey project {is} summarized in papers by \citet{2017PASJ...69...78U},\citet{2019PASJ...71S...2T}, and \citet{2022PASJ...74...24K}. 
{Cube} data calibrated to the main-beam temperature 
{are available} at the Japanese Virtual Observatory (JVO\footnote{https://jvo.nao.ac.jp/portal/nobeyama/fugin.do}).
{We smoothed the cube data convolving them with the two-dimensional Gaussian function of \timeform{35"} to achieve a spatial resolution of $\sim$\timeform{40"}. The spatial resolution corresponds to the physical scale of $\sim 0.2$ pc at a distance of 1 kpc from the solar system.}
{The grid size of the two-dimensional longitude-velocity data used in this article is $(l,v)=$ (40\arcsec, 1 \kms), which is re-gridded using MIRIAD software package \citep{1995ASPC...77..433S}.}
The noise levels of the root mean square are {$\sim 0.2$ K in $^{12}$CO $J=$1--0, $\sim 0.05$--$0.09$ K in $^{13}$CO $J=$1--0} at the non-detection velocity channels on the LVD averaged over the Galactic latitude range of $\timeform{-0.05D} \le b \le +\timeform{0.05D}$.

\subsection{Mopra 22-m telescope} 
We utilized the $^{12}$CO and $^{13}$CO $J$~=~1--0 archival Galactic plane CO survey data obtained by the Mopra 22 m telescope \citep{2013PASA...30...44B,2015PASA...32...20B,2018PASA...35...29B,2023PASA...40...47C}\footnote{https://mopracosurvey.wordpress.com}. The survey area is $\timeform{250D}\le l\le \timeform{355D}$ and $|b|\le \timeform{1D}$ \citep{2023PASA...40...47C}.
The Mopra telescope is operated by the Australia Telescope National Facility (ATNF) in the Warrumbungle Mountains. 
The half-power beam width of Mopra at 115 GHZ is \timeform{33"}. The survey data are converted to the main-beam temperature ($T_{\rm MB}$) from the antenna temperature ($T_{\rm A}^*$) using the relation of $T_{\rm MB} = T_{\rm A}^*/\eta$ with the extended beam efficiency of $\eta=0.55$ \citep{2005PASA...22...62L}. Some observations were made remotely from Nagoya University in Japan using an internet connection.
The spatial and velocity resolutions of the data release 4 (DR4) are \timeform{36"} and 0.1 \kms, respectively.
{We smoothed the cube data convolving them with the two-dimensional Gaussian function of \timeform{17"} to achieve a spatial resolution of $\sim$\timeform{40"}. The spatial resolution corresponds to the physical scale of $\sim 0.2$ pc at a distance of 1 kpc from the solar system.}
{The grid size of the two-dimensional longitude-velocity data used in this article is $(l,v)=$ (40\arcsec, 1 \kms) regridded using MIRIAD software package \citep{1995ASPC...77..433S} as well as the Nobeyama CO data.}
The noise levels of the root mean square are {$\sim 0.2$--$0.3$ K in $^{12}$CO $J=$1--0 and $\sim 0.1$ K in $^{13}$CO $J=$1--0} at the non-detection velocity channels on the LVD averaged over the Galactic latitude range of $\timeform{-0.05D} \le b \le +\timeform{0.05D}$.
The Mopra CO data were retrieved from the portal page\footnote{https://doi.org/10.25919/9z4p-mj92}.

\section{Methods}
\begin{figure*}[h]
%\begin{center} 
 \includegraphics[width=17.5cm]{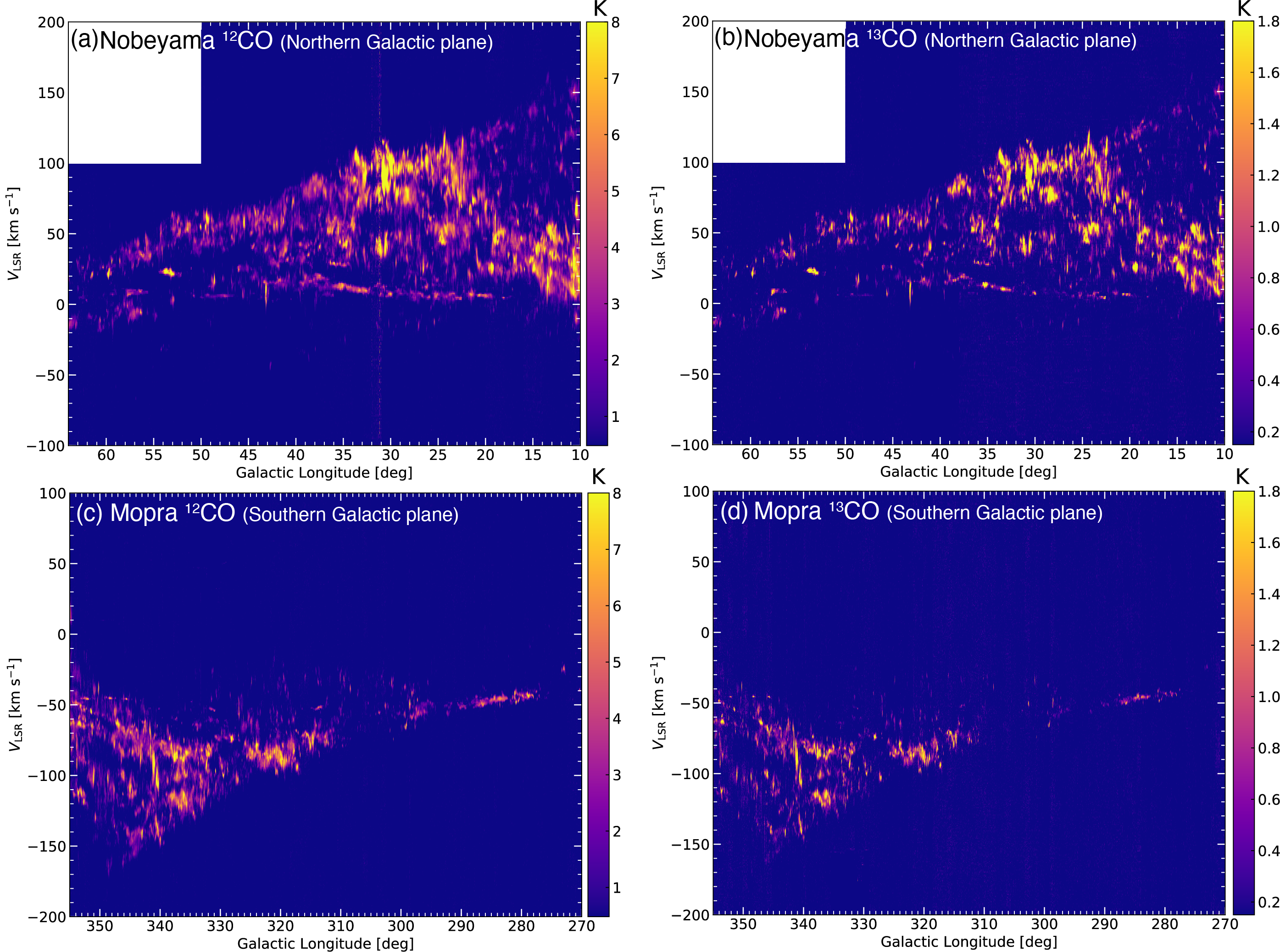}
%\end{center}
\caption{Longitude-velocity diagrams of (a) $^{12}$CO and (b) $^{13}$CO~$J$~=~1--0 in the northern Galactic plane obtained by the Nobeyama 45-m telescope, respectively. {The bright vertical line at $l=$\timeform{31D} in panel (a) is an artifact, we exclude analysis of these pixels in this paper.} Longitude-velocity diagrams of (c) $^{12}$CO and (d) $^{13}$CO~$J$~=~1--0 in the southern Galactic plane obtained by the Mopra 22-m telescope, respectively. 
The intensities are averaged over the Galactic latitude range from $\timeform{-0.05D}$ to $\timeform{+0.05D}$. Alt text: Longitude velocity diagrams of 12CO and 13CO in the northern and southern Galactic plane.}
\label{lvmap}
\end{figure*}
Figures \ref{lvmap} (a) and (b) show the $^{12}$CO and $^{13}$CO {LVDs} with the longitude range of $\timeform{10D} \le l \le \timeform{64D}$ of the northern Galactic plane obtained with Nobeyama, respectively. {The bright vertical line at $l=$\timeform{31D} in Figure \ref{lvmap}(a) is an artifact, we exclude analysis of these pixels in this paper.}
Figures \ref{lvmap} (c) and (d) present the $^{12}$CO and $^{13}$CO LVDs with the longitude range of $\timeform{270D} \le l \le \timeform{355D}$ of the southern Galactic plane obtained with Mopra, respectively. The intensities are averaged over the Galactic latitude range of $\timeform{-0.05D} \le b \le +\timeform{0.05D}$.
The $^{13}$CO $J$~=~1--0 {emission} traces denser components {with a density of $\sim 10^3$ cm$^{-3}$ within the more extended molecular gas traced by $^{12}$CO $J$~=~1--0 with a density of $\sim 10^2$ cm$^{-3}$ in the Galactic plane \citep{2017PASJ...69...78U,2019PASJ...71S...2T}.}

%We calculated the column densities of molecular hydrogen using the $^{12}$CO and $^{13}$CO $J=$1-0 intensities in the longitude-velocity space presented in Figure \ref{lvmap}. 
In this paper, we analyzed the data on the LVDs in Figure \ref{lvmap} for which both the $^{12}$CO and $^{13}$CO emission exceed $5\sigma$, corresponding to {$1$ K and $0.5$ K for Nobeyama and $1.5$ K and $0.5$ K} for Mopra, respectively.
The H$_2$ column density per {unit velocity} is derived assuming the local thermodynamic equilibrium (LTE) as the following procedures based on \citet{2008ApJ...679..481P} and \citet{2020MNRAS.497.1851S}.
%The H$_2$ column density is taken from the $^{12}$CO integrated intensity by assuming the $\Xgeneral$ factor from the equation (\ref{XCO}).
The brightness temperature ($T_{\rm B}$) of the CO intensity is given by
\begin{equation}
T_{\rm B} = T_0
\left(\frac{1}{e^{T_0/\Tex}-1} - \frac{1}{e^{T_0/T_{\rm bg} }-1}\right)
\left(1-e^{-\tau}\right)\ [{\rm K}],
\label{Tb}
\end{equation} 
where $T_{\rm ex}$, $\tau$, and {$T_{\rm bg}=2.73$} K are the excitation temperature, optical depth, and the temperature of the cosmic microwave background radiation.
$T_0=h \nu/k$ is the Planck temperature, with $h$, $\nu$, and $k$ being the Planck constant, rest frequency, and Boltzmann constant, respectively. 

If we assume that the $^{12}$CO line is optically thick, the excitation temperature is given by

\begin{equation}
\Tex=T_{0}^{115} \bigg/ {\rm ln} \( 1+\frac{T_{0}^{115}}{T_{\rm B}(^{12}{\rm CO})+{0.836}}  \)\ [{\rm K}],
\label{Tex}
\end{equation}
where $T_{\rm B}(^{12}{\rm CO})$ and $T_{0}^{115}={5.53}$ K correspond to the $^{12}$CO brightness temperature and the Planck temperature at the rest frequency of $^{12}$CO $J=$1-0, respectively. $T_{\rm ex}$ at each pixel is calculated using the brightness temperature on the LVDs. 
If we assume that the excitation temperature is the same for the $^{12}$CO and $^{13}$CO $J$~=~1--0 transitions, the {$^{13}$CO} optical depth ($\tau_{\rm 13}$) is given by
\be
\tau_{\rm 13}=-{\rm ln} 
\(1-\frac{T_{\rm B}(^{13}{\rm CO)}/T_{0}^{110} }{(e^{T_{0}^{110}/\Tex}-1)^{-1}- {0.168}} \),
\label{tau13}
\ee
where $T_{\rm B}(^{13}{\rm CO})$ and $T_{0}^{110}={5.29}$ K represent the {brightness temperature} of $^{13}$CO at {unit velocity} and the Planck temperature at the rest frequency of $^{13}$CO $J=$1-0, respectively. 
The $^{13}$CO column density is expressed as
\be
N_{\rm ^{13}CO}=3.0\times 10^{14} ~ \frac{\tau_{\rm 13}}{1-e^{-\tau_{\rm 13}}}
\frac{I_{\rm ^{13}CO}}{ 1-e^{-T_{0}^{110}/\Tex}}\ [{\rm cm^{-2}}],
\label{column}
\ee
where $I_{\rm ^{13}CO}$ is the $^{13}$CO integrated intensity.
Then, we convert $N_{\rm ^{13}CO}$ to the H$_2$ column density using the abundance ratio of H$_2$ to $^{13}$CO molecules ($Y_{\rm^{13}CO}$) given by
\be
N({\rm H_2})_{\rm 13L}=Y_{\rm^{13}CO} N_{\rm ^{13}CO}\ [{\rm cm^{-2}}].
\label{YN}
\ee
Here, $Y_{\rm ^{13}CO}$ is the function of the galactocentric distance ($R_{\rm GC}$) expressed as
\be
Y_{\rm ^{13}CO}={6.21 R_{\rm GC}+18.71 \over {Z_{\rm CO}}},
\label{Cab}
\ee
This relation is derived from the abundance ratios $[^{12}$C]/[$^{13}$C]$=6.21 R_{\rm GC}+18.71$ \citep{2005ApJ...634.1126M} and {$Z_{\rm CO}=$[$^{12}$CO]/[H$_2$]$=1.1\times 10^{-4}$\citep{2010ApJ...721..686P}.} 
{If we introduce a scaling factor of $\alpha = 1.1\times10^{-4}/Z_{\rm co}$, $Y_{\rm ^{13}CO}$ is also expressed as}
\be
{Y_{\rm ^{13}CO}=\left({6.21 R_{\rm GC}+18.71 \over 1.1\times10^{-4}}\right)\alpha.}
\label{Cab2}
\ee
{In this paper, we adopt $\alpha=1$ for calculations unless otherwise stated (see the following sections).}
If we assume a pure circular rotation of the molecular gas in the Galactic disk, the galactocentric distance is given by
\begin{equation}
R_{\rm GC} = {R_0 V_{\rm rot} \sin{l} \over V_{\rm LSR}+V_0\sin{l}},
\label{eq:rot}
%V_{\rm LSR} = \left(\frac{V(R)}{R} - \frac{V_{0}}{R_{0}} \right)R_{0}\sin{l},
\end{equation}
where $V_{\rm rot}$ is the circular rotation velocity derived from a rotation curve of the inner Milky Way obtained by high-resolution HI and CO-line data using the terminal velocity method as shown in Figure \ref{rotcurve} \citep{2025PASJ...77.1335S}. $V_0$ is the circular velocity of the local standard of rest (LSR) at the Sun, $R_{0}$ is the distance from the Galactic center to the Sun, $V_{\rm LSR}$ is the radial velocity of the CO-line and $l$ is the Galactic longitude. 
In this paper, the Galactic constants are adopted as $R_{0}= 8.178$ kpc and $V_{0}= 235.1$ km s$^{-1}$. 
$R_0$ is obtained by the orbital motion of a S2 star around the massive black hole Sagittarius A* \citep{2019A&A...625L..10G}.
$V_{0}$ is taken from the solar angular velocity based on the very long baseline interferometry (VLBI) astrometry results \citep{2019ApJ...885..131R,2020PASJ...72...50V} and solar local motion \citep{2010MNRAS.403.1829S}.

\begin{figure}[h]
%\begin{center} 
 \includegraphics[width=9.5cm]{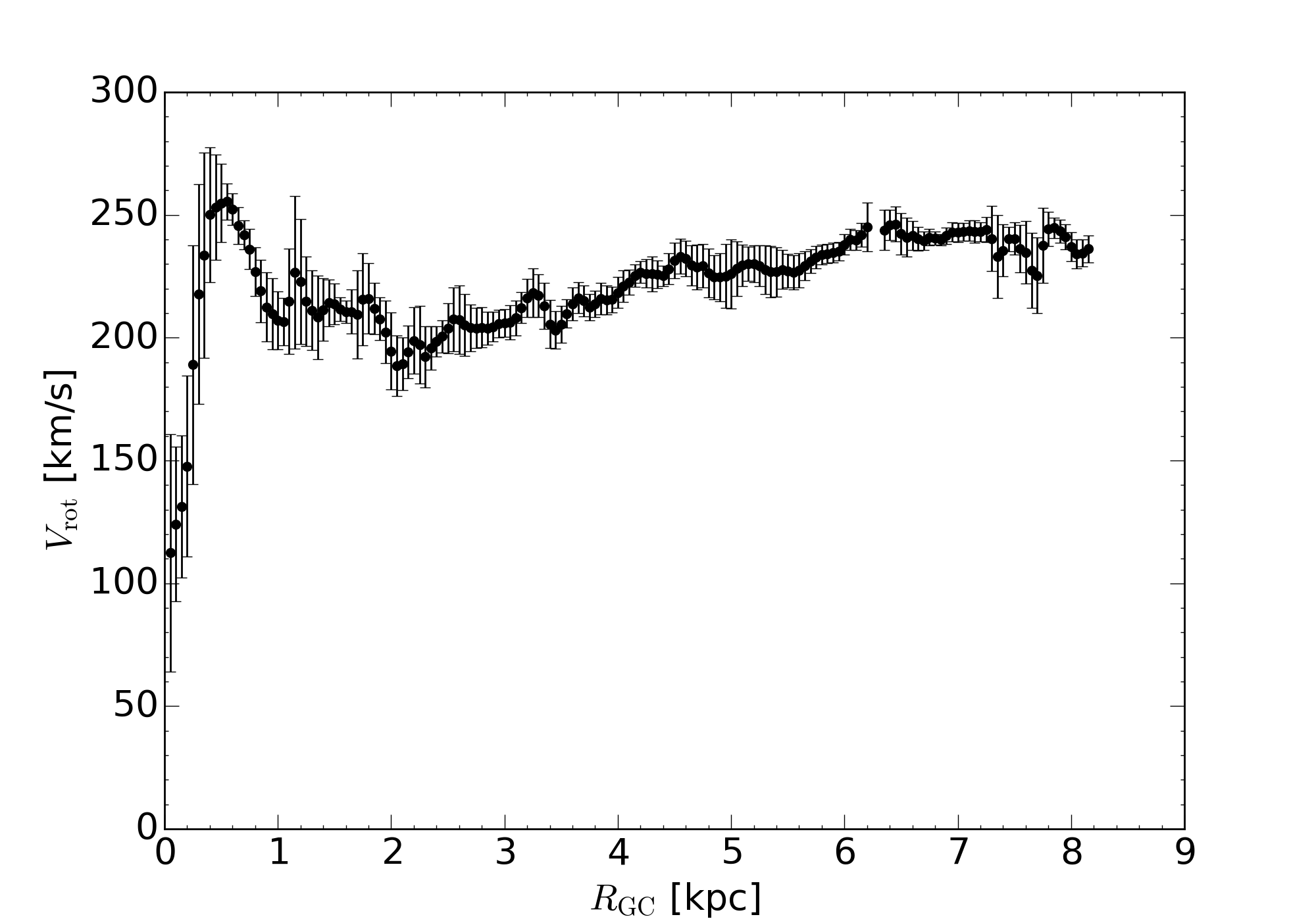}
%\end{center}
\caption{The rotation curve of the inner Milky Way obtained by the HI and CO line data using the terminal velocity method \citep{2025PASJ...77.1335S}. Alt text: The rotation curve of the inner Milky Way.}
\label{rotcurve}
\end{figure}
%\section{{The $X_{\rm CO,eff}$ longitude-velocity diagrams}}
Then we calculate the column density H$_2$ for {unit velocity}, which is defined as the spectral column density (SCD) of ${\rm SCD}_{\rm 13L}$ obtained by the $^{12}$CO and $^{13}$CO $J$~=~1--0 intensities \citep{2020MNRAS.497.1851S,2024MNRAS.527.9290K,2024PASJ...76..579K}.
The ${\rm SCD}_{\rm 13L}$ is given by
\begin{align}
{\rm SCD}_{\rm 13L} =3.0\times 10^{14}~ \frac{{\tau_{13}}}{1-e^{-{\tau_{13}}}}& \frac{Y_{\rm^{13}CO} T_{\rm B}(^{13}{\rm CO})}{ 1-e^{-T_{0}^{110}/\Tex}{\Delta v}}\notag \\ &{\rm [cm^{-2} (km\ s^{-1})^{-1}]},
\label{SCD13L}
\end{align}
{where $\Delta v$ is unit velocity as 1 \kms in this paper.}
%{If SCD$_{\rm 13L}$ traces true column density in molecular clouds, the $^{13}$CO-based $X_{\rm CO}$ factor (hereafter $X_{\rm CO,eff}$) is given by
If SCD$_{\rm 13L}$ provides a reliable estimate of the true H$_2$ spectral column density, we define the effective $X_{\rm CO}$ factor ($X_{\rm CO,eff}$)
\begin{align}
X_{\rm CO,eff} =  {{\rm SCD}_{\rm 13L} \over T_{\rm B}(^{12}{\rm CO})}\ \ 
{\rm [H_2\ cm^{-2} (K\ km\ s^{-1})^{-1}]}.
\label{XCOeff}
\end{align}
$X_{\rm CO,eff}$ can be regarded as an "effective CO-to-H$_2$ conversion factor" on molecular-cloud scales {($\sim 10$ pc)}.
The $^{12}$CO intensity-weighted mean $X_{\rm CO,eff}$ is calculated as
\begin{align}
<X_{\rm CO,eff}>_{\rm 12CO} = {\sum_i T_{{\rm B},i}(^{12}{\rm CO})X_{{\rm CO, eff},i} \over \sum_i T_{{\rm B},i}(^{12}{\rm CO})}\ \ 
\notag\\{\rm [H_2\ cm^{-2} (K\ km\ s^{-1})^{-1}]}.
\label{XCOeffwmean}
\end{align}
$X_{{\rm CO, eff},i}$ and $T_{{\rm B},i}(^{12}{\rm CO})$ correspond to the effective CO-to-H$_2$ conversion factor and $^{12}$CO brightness temperature in the $i$th pixel on the longitude-velocity space.
{Substituting equation (\ref{XCOeff}) into (\ref{XCOeffwmean}), the $T_{{\rm B},i} (^{12}{\rm CO})$ terms cancel out, we obtain }
\begin{align}
{<X_{\rm CO,eff}>_{\rm 12CO} = {\sum_i {\rm SCD}_{{\rm 13L},i} \over \sum_i\ T_{{\rm B},i}(^{12}{\rm CO})}\ {\rm [H_2\ cm^{-2} (K\ km\ s^{-1})^{-1}]}}.
\label{XCOeffwmean2}
\end{align}
{$\sum_i\ T_{{\rm B},i}(^{12}{\rm CO})$ and $\sum_i\ {\rm SCD}_{{\rm 13L},i}$ is the $^{12}$CO total brightness temperature and total spectral column density within the LVD. These calculation results correspond to the $^{12}$CO integrated intensity [$I_{\rm ^{12}CO}$] and H$_2$ column density based on the $^{13}$CO integrated intensity [$N({\rm H_2})_{\rm 13L}$]. Thus, $<X_{\rm CO,eff}>_{\rm 12CO}$ can be interpreted as the global $X_{\rm CO}$ value integrated over the entire observed clouds.}
%{$<X_{\rm CO,eff>_{\rm 12CO}}$ provides a more appropriate estimate of the local CO-to-H$_2$ conversion factor in dense regions of molecular clouds traced by the $^{13}$CO emission compared with the conventional $X_{\rm CO}$ factor. 
On the other hand, individual $X_{\rm CO, eff}$ measurements do not reflect the optical depth variations resulting from total line width changes as $T_{\rm B}{\rm (^{12}CO)}$ is saturated due to optical thickness. This effect from velocity dispersion can be a critical driver for $X_{\rm CO}$ variations in star-forming environments at galaxies (e.g., \cite{2012MNRAS.421.3127N,2024ApJ...961...42T}).
We present the properties and spatial distributions of $X_{\rm CO,eff}$ and the value of $<X_{\rm CO,eff>_{\rm 12CO}}$ in the following sections.}

\section{Scatter plots of $X_{\rm CO,eff}$ with $T_{\rm ex}$ and $\tau_{\rm 13}$}
\begin{figure}[h]
%\begin{center} 
 \includegraphics[width=8.5cm]{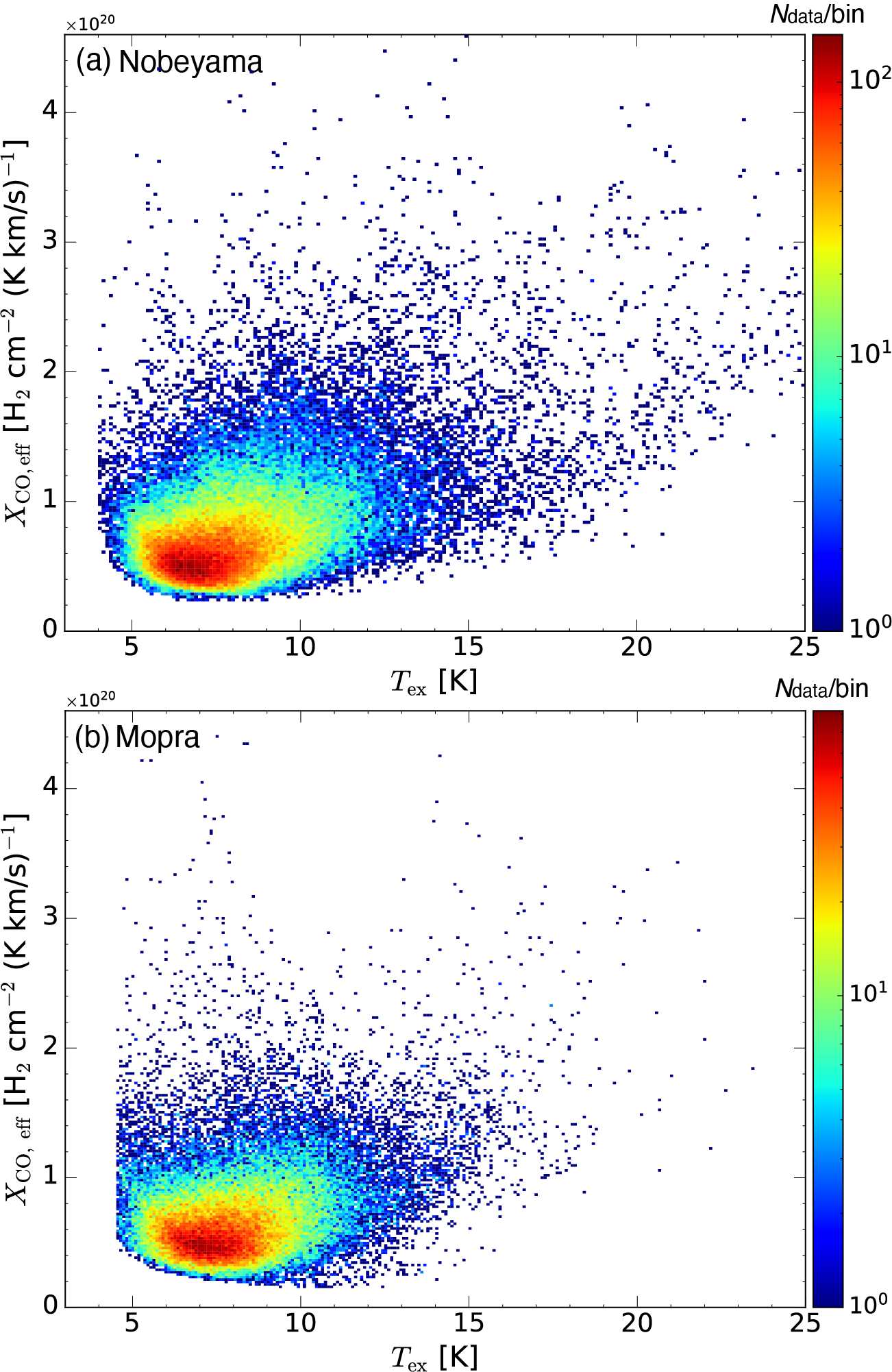}
%\end{center}
\caption{{Scatter plots between $T_{\rm ex}$ and $X_{\rm CO,eff}$ in the (a) northern and (b) southern Galactic plane obtained by the Nobeyama 45-m and Mopra 22-m telescopes, respectively. The plots show regions where both the $^{12}$CO and $^{13}$CO intensities exceed $5\sigma$. Alt text: Scatter plots between excitation temperature and XCO,eff in the northern and southern Galactic plane.}}
\label{texx13co}
\end{figure}

\begin{figure*}[h]
%\begin{center} 
 \includegraphics[width=18cm]{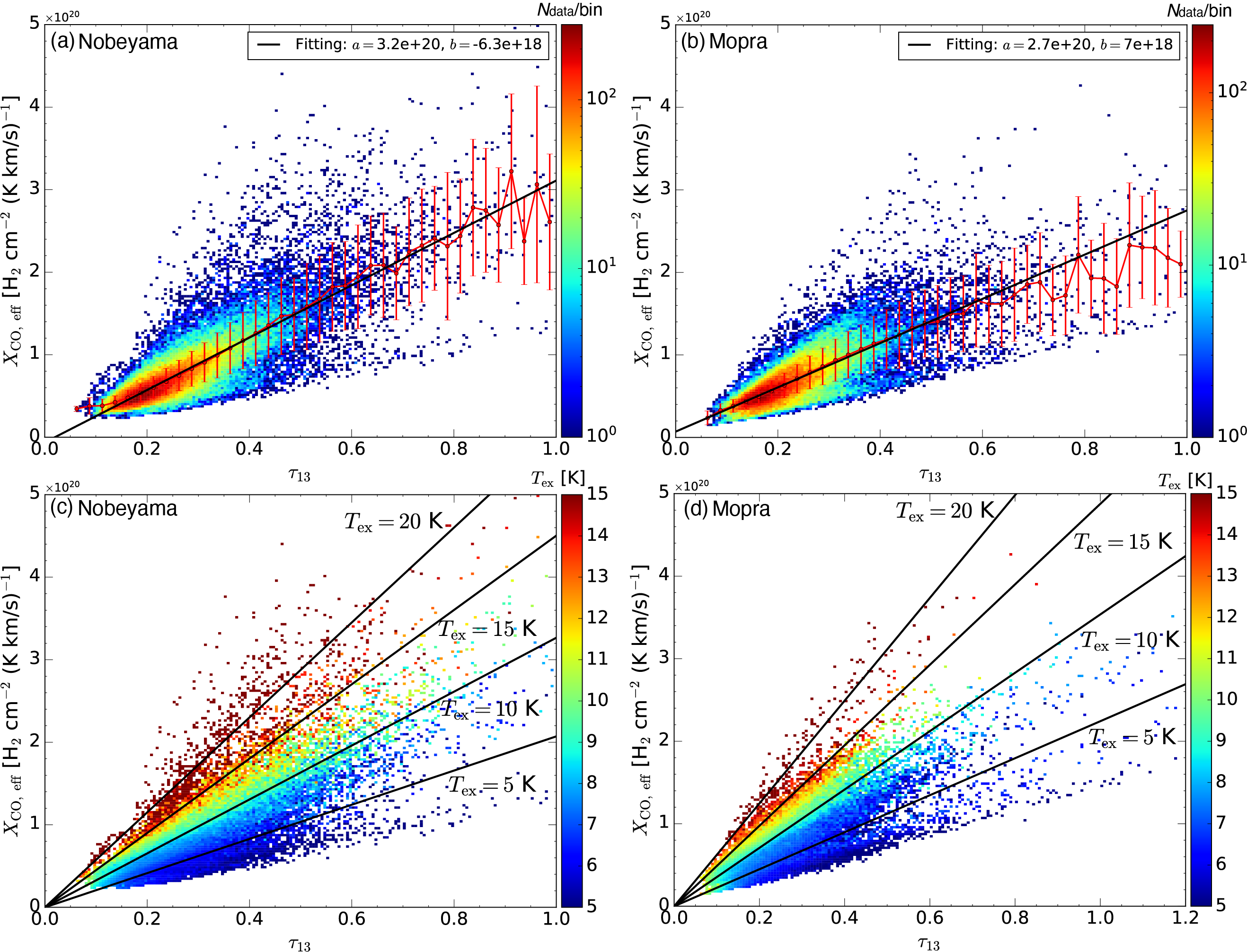}
%\end{center}
\caption{Scatter plots between $\tau_{\rm 13}$ and $X_{\rm CO,eff}$ in the (a) northern and (b) southern Galactic plane obtained by the Nobeyama 45-m and Mopra 22-m telescopes, respectively. The error bars show the standard deviation of $X_{\rm CO,eff}$ within each bin. The black lines indicate the fitting results by a linear function. {(c) Same as panel (a), but for color bar as $T_{\rm ex}$. The black lines show the theoretical lines of $T_{\rm ex}=5,10,15,20$ K. (d) Same as panel (b), but for color bar as $T_{\rm ex}$. The black lines show the theoretical lines of $T_{\rm ex}=5,10,15,20$ K.} The plots show regions where both the $^{12}$CO and $^{13}$CO intensities exceed $5\sigma$. Alt text: Scatter plots between optical depth and XCO,eff in the northern and southern Galactic plane.}
\label{taux13co}
\end{figure*}
\clearpage
To investigate the properties of $X_{\rm CO,eff}$, we examined its correlations with the excitation temperature ($T_{\rm ex}$) and {$^{13}$CO} optical depth ($\tau_{\rm 13}$).
Figures \ref{texx13co}(a) and (b) present scatter plots between $T_{\rm ex}$ and {$X_{\rm CO,eff}$} of the northern and southern Galactic plane, respectively.
%Although $X_{\rm CO,eff}$ exhibits substantial scatter, the binned mean values show a nonlinear increase with increasing $T_{\rm ex}$. In particular, the Mopra data for the southern Galactic plane show a downward-curving trend (Figure \ref{taux13co}b). Therefore, {we fitted this relationship for the northern and southern Galactic plane with a quadratic function of}
%\begin{align}
%{X_{\rm CO,eff} = a(T_{\rm ex}-p)^2 + q},
%\end{align}
%{where $a$,$p$, and $q$ is fitting parameter. We present the fitting results errors, and correlation coefficient in Table \ref{tab1}.}

%\begin{table*}[hbtp]
%\color{red}
%\caption{Fitting results and correlation coefficient of the $X_{\rm CO,eff}$--$T_{\rm ex}$ plot in Figure \ref{texx13co}.}
%\begin{tabular}{ccccc}\hline
% Data & $a$ & $p$ & $q$ & C.C\\
%(1) & (2)& (3) & (4) & (5)  \\
%\hline 
%Nobeyama &$3.4\times10^{17}\pm9.2 \times 10^{15}$&$-1.6\pm 0.34$&$4.2 %\times 10^{19}\pm1.4\times10^{18}$&$0.50$ \\
%Mopra &$1.3\times10^{18}\pm 2.2 \times 10^{16}$&$7.1\pm 0.04$&$6.4 %\times 10^{19}\pm1.4\times10^{17}$&$0.30$ \\
%\hline
%\label{tab1}
%\end{tabular}\\
%{\raggedright Notes. --- Columns: (1) Telescope name (2),(3), and (4) %Fitting results and $1 \sigma$ errors. (5) Correlation coefficient \par}
%\end{table*}

%\begin{align}
%{X_{\rm CO,eff}} &= {(3.4\times 10^{17}\pm9.2 \times 10^{15})(T_{\rm ex}+1.6)^2} \notag\\& 
%{+4.3\times 10^{19}} \  
%{\rm[\ H_2\ cm^{-2} (K\ km\ s^{-1})^{-1}]}&{\rm and}\\
%{X_{\rm CO,eff}} &= {1.2\times 10^{18}(T_{\rm ex}-3.5)^2}\notag\\
%&{+6.4\times 10^{19}} \  
%{\rm [\ H_2\ cm^{-2} (K\ km\ s^{-1})^{-1}]}&
%\end{align}
{The $T_{\rm ex}-X_{\rm CO, eff}$ plot shows the flat and large scatters in Figure \ref{texx13co}}.
Our results indicate that the use of a constant $X_{\rm CO}$ factor in the whole of a molecular cloud might either underestimate or overestimate the H$_2$ column density, depending on $T_{\rm ex}$.
%Since $T_{\rm ex}$ is derived from $T_{\rm B}({\rm ^{12}CO)}$ and $T_{\rm ex}$-dependent terms are included in the LTE column-density calculation (equations of \ref{Tex} and \ref{column}), we point out that  part of the observed $X_{\rm CO,eff}$-$T_{\rm ex}$ trend might also arise from the mathematical dependence of the derived quantities.
{Since $T_{\rm ex}$ is expected to increase with increasing $T_{\rm B}$, which should lead to an anti-correlation between $X_{\rm CO}$ and $T_{\rm ex}$. Thus, the resulting large scatters cannot be explained by mathematical dependence and are also contrary to theoretical model (e.g., \cite{2012MNRAS.421.3127N,2012ApJ...751...10P,2013ARA&A..51..207B,2020ApJ...903..142G}).}
{Indeed, previous cloud-scale $X_{\rm CO}$ studies show that $X_{\rm CO}$ anti-correlates with gas kinetic temperature based on the non-LTE analysis using multiple CO isotopologue lines (e.g., \cite{2015ApJS..216...18N,2023ApJ...950..119T,2024ApJ...971..176H}).} 
{We suggest that the LTE assumption led to a systematic underestimation of spectral column density and overestimation of $T_{\rm ex}$ in regions where $^{13}$CO is sub-thermally excited, both of which could flatten out the anti-correlation between $X_{\rm CO}$ and $T_{\rm ex}$. Thus, the $T_{\rm ex}-X_{\rm CO, eff}$ with flat and large scatters found in Figure \ref{texx13co} may originate from the LTE assumption.}

Similarly, we investigated the correlation between $X_{\rm CO,eff}$ and the optical depth ($\tau_{\rm 13}$). Figures \ref{taux13co} (a) and (b) show the scatter plots between $X_{\rm CO,eff}$ and $\tau_{\rm 13}$ of the northern and southern Galactic plane, respectively. $X_{\rm CO,eff}$ tends to increase monotonically with increasing $\tau_{\rm 13}$. We fitted this relation with a linear function of 
\begin{align}
{X_{\rm CO,eff} = a\tau_{\rm 13} + b,}
\end{align}
{where $a$ and $b$ is the fitting parameter. We present the fitting results, errors, and {Pearson} correlation coefficients for the northern and southern Galactic plane in Table \ref{tab2}. The variation of $X_{\rm CO,eff}$ with $\tau_{\rm 13}$ implies that the uncertainty introduced by adopting a constant $X_{\rm CO}$ depends on the $^{13}$CO optical depth.}

%\begin{align}
%{X_{\rm CO,eff}} &= {3.1\times10^{20}\tau_{\rm 13}}\notag
%\\&{-4.4\times 10^{18}} \  
%{\rm \ [H_2\ cm^{-2} (K\ km\ s^{-1})^{-1}]}&\ {\rm and}\\
%{X_{\rm CO,eff}} &= {2.6\times10^{20}\tau_{\rm 13}}\notag
%\\&{+9.0\times10^{18}} \  
%{\rm [H_2\ cm^{-2} (K\ km\ s^{-1})^{-1}]}&
%\end{align}
The correlations show no significant differences between the northern and southern Galactic plane in $\tau_{\rm 13}$-$X_{\rm CO,eff}$ plots.
The positive correlation between $X_{\rm CO,eff}$ and $\tau_{\rm 13}$ is partly expected because the optical-depth correction factor, $\tau_{\rm 13}/(1-e^{-\tau_{\rm 13}})$, is explicitly included in the LTE column-density calculation (equations \ref{column} and {\ref{SCD13L}}).
{This result is also consistent with the non-LTE analysis reported by previous cloud-scale $X_{\rm CO}$ studies of external galaxies (e.g., \cite{2023ApJ...950..119T,2024ApJ...971..176H}).}

{To investigate the origin of the residuals from the linear fitting, we produced scatter plots in Figures \ref{taux13co}(c) and (d) with the data points color-coded according to $T_{\rm ex}$. The black lines represent the theoretical relations for $T_{\rm ex}=5,\ 10,\ 15,$ and $20$ K, calculated using Equations (\ref{SCD13L}) and (\ref{XCOeff}), where $R_{\rm GC}$ was set to the median value of the data points for each of the Nobeyama ($R_{\rm GC}=$ 4.85 kpc) and Mopra ($R_{\rm GC}= 5.50$ kpc) datasets. These results indicate that the differences in the slopes of the scatter plots can be explained by variations in $T_{\rm ex}$.}

{Furthermore, we investigate the dependence on the [$^{12}$CO]/[H$_2$] abundance ratio. Previous studies reported that the $[{\rm ^{12}CO]/[H_2]}$ abundance ratio has the variability from $10^{-5}$ to $10^{-4}$ in the Galactic molecular clouds (e.g., \cite{1982ApJ...262..590F,1994ApJ...428L..69L,2013ARA&A..51..207B}).
%Thus, we produced similar plots for a scaling factor $\alpha=10$ in Figures \ref{taux13co}(e) and (f). 
Equations (\ref{tau13}), (\ref{Cab2}), (\ref{SCD13L}), and (\ref{XCOeff}) show that $\tau_{13}$ is independent of $\alpha$, whereas only $X_{\rm CO,eff}$ is scaled by a factor of $\alpha$. Therefore, the entire distribution in the $\tau_{13}$-$X_{\rm CO,eff}$ plots is shifted upward along the $y$-axis by one order of magnitude when $\alpha$ is increased from 1 to 10. This indicates that the proportional $\tau_{13}$-$X_{\rm CO,eff}$ relation is independent of the assumed the [$^{12}$CO]/[H$_2$] abundance ratio.}
%The observed scatter around this expected dependence might reflect variations in $T_{\rm ex}$, abundance ratio, and/or the physical conditions of molecular clouds.

\begin{table*}[hbtp]
%\color{red}
\caption{Fitting results and the {Pearson} correlation coefficient of the $\tau_{\rm 13}$-$X_{\rm CO,eff}$ plot in Figure \ref{taux13co}.}
\begin{tabular}{ccccc}\hline
 Data & $a$ & $b$  & C.C\\
(1) & (2)& (3) & (4)  \\
\hline 
Nobeyama &$3.2\times10^{20}\pm 8.2 \times 10^{17}$&$-6.3 \times 10^{18}\pm 2.3\times10^{17}$&$0.82$ \\
Mopra &$2.7\times10^{20}\pm 8.4 \times 10^{17}$&$7.0 \times 10^{18}\pm 2.1\times10^{17}$&$0.79$ \\
\hline
\label{tab2}
\end{tabular}\\
{\raggedright Notes. --- Columns: (1) Telescope name (2) and (3) Fitting results and $1 \sigma$ errors (4) {Pearson} correlation coefficient \par}
\end{table*}

\section{Radial variation of {$X_{\rm CO,eff}$}}
\label{sec:4}

\begin{figure}[h]
%\begin{center} 
 \includegraphics[width=8.5cm]{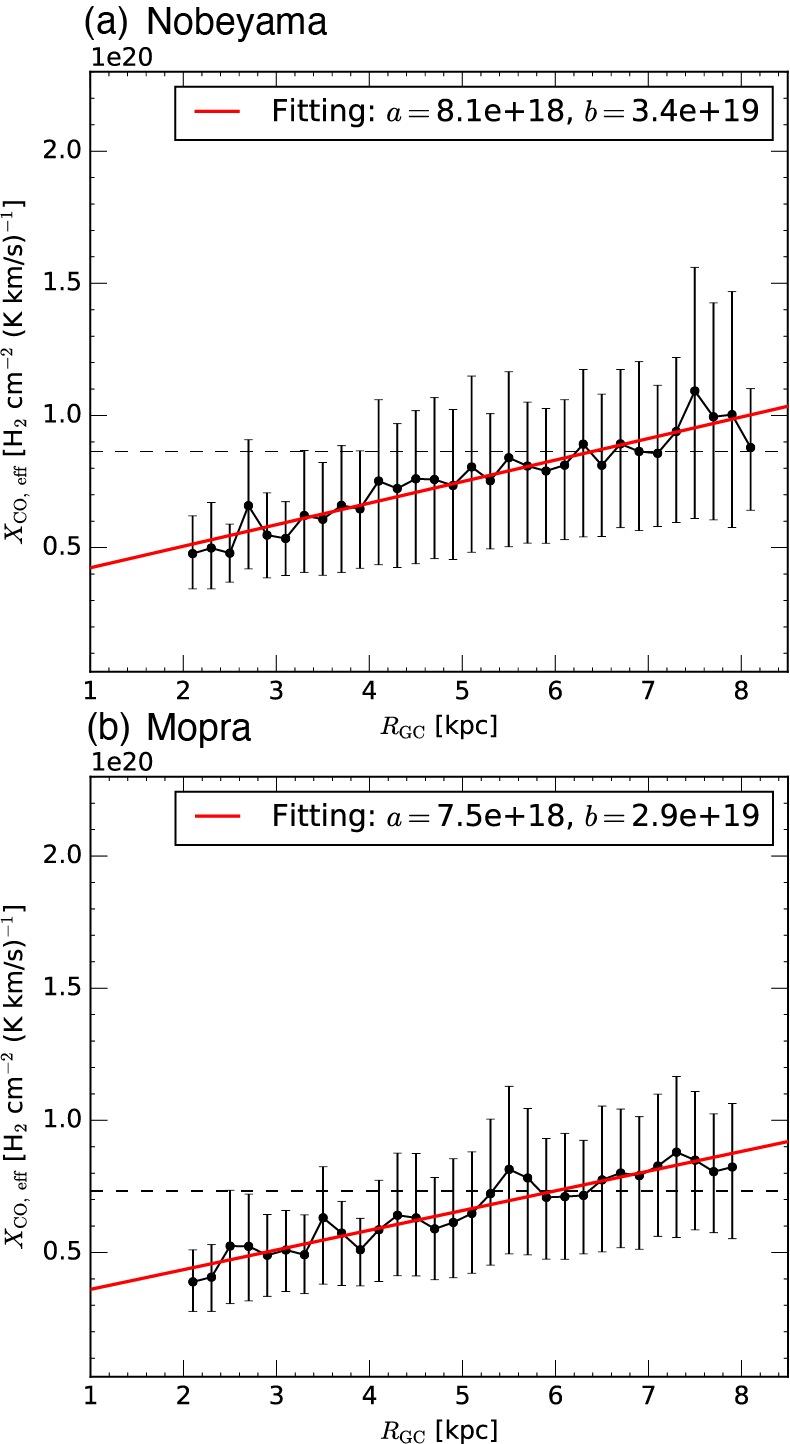}
%\end{center}
\caption{Radial variation of {$X_{\rm CO,eff}$} in the (a) northern and (b) southern Galactic plane obtained by the Nobeyama 45-m and Mopra 22-m telescope, respectively. The black horizontal dotted line indicates the $^{12}$CO-intensity-weighted mean value of $X_{\rm CO,eff}$. The error bars show the standard deviation of $X_{\rm CO,eff}$ within each bin. The red lines indicate the linear fitting results. The plots show regions where both the $^{12}$CO and $^{13}$CO intensities exceed $5\sigma$. Alt text: Radial variation of XCO,eff in the northern and southern Galactic plane.}
\label{radial} 
\end{figure}
In order to reveal the variation of $X_{\rm CO,eff}$ with galactocentric distance, we made the radial profiles of $X_{\rm CO,eff}$ in the inner disk assuming the pure circular rotation of the molecular gas in the Galactic disk. Galactocentric distances are derived from the equation (\ref{eq:rot}) and the rotation curve presented in Figure \ref{rotcurve}. 
Figures \ref{radial}(a) and (b) show the radial profile of $X_{\rm CO,eff}$. 
 {$X_{\rm CO,eff}$} increases with the galactocentric distance despite local variations. 
Then, we performed the linear fitting of $X_{\rm CO,eff}=aR_{\rm GC} + b$ and obtained the following relations of
\begin{align}
{X_{\rm CO,eff}} &= {(8.1\pm 0.5)\times10^{18}} R_{\rm GC} \notag
\\&{+ (3.4 \pm 0.3)\times10^{19}}\  {\rm [H_2\ cm^{-2} (K\ km\ s^{-1})^{-1}]}&\ {\rm and}\\
{X_{\rm CO,eff}} &={(7.5 \pm 0.5)\times10^{18}} R_{\rm GC}\notag
\\&{+ (2.9 \pm 0.3)\times10^{19}}\  {\rm [H_2\ cm^{-2} (K\ km\ s^{-1})^{-1}]}
\end{align}
for the northern and southern Galactic plane, respectively.
Our analysis of the high-resolution CO isotopologue data suggests that {$X_{\rm CO,eff}$} increases approximately linearly with galactocentric distance, rather than following an exponential trend proposed by \citet{1996PASJ...48..275A}, in the inner Milky Way disk.
The increase in {$X_{\rm CO,eff}$} with galactocentric distance might be consistent with the decline in metallicity toward the outer Galaxy \citep{1996PASJ...48..275A,2013A&A...554A.132G,2023ApJ...954..198M}.
The radial increase is qualitatively consistent with the metallicity gradient in the Galactic disk, although the assumed CO abundance ratio might also affect the derived radial trend.

\section{{The $X_{\rm CO,eff}$ longitude-velocity diagrams}}
\begin{figure}[h]
%\begin{center} 
 \includegraphics[width=8.5cm]{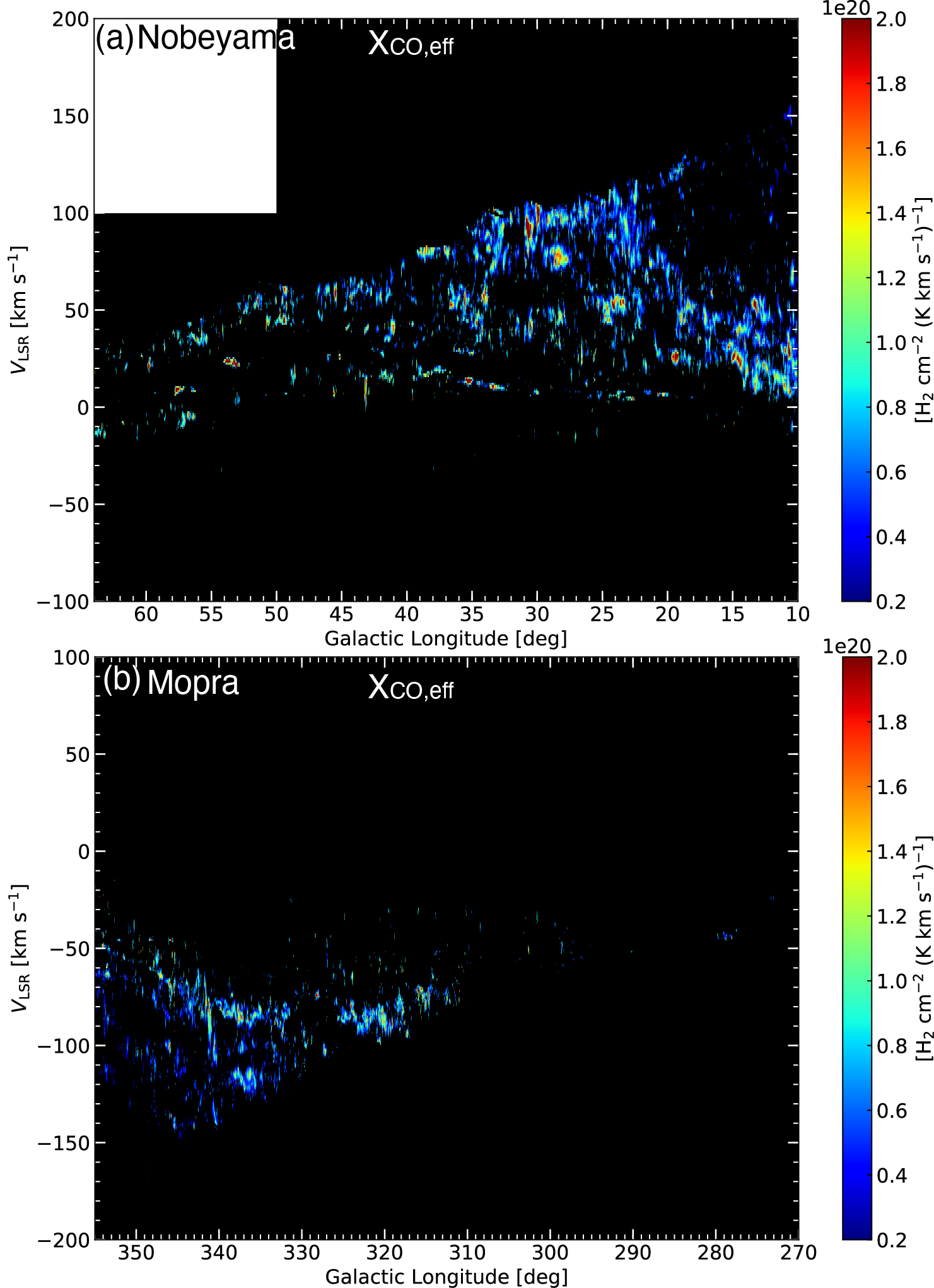}
%\end{center}
\caption{{Longitude-velocity distributions of $X_{\rm CO,eff}$ in the (a) northern and (b) southern Galactic plane obtained by the Nobeyama 45-m and Mopra 22-m telescopes, respectively. The plots show regions where both the $^{12}$CO and $^{13}$CO intensities exceed $5\sigma$. Alt text: Longitude velocity distributions of XCO,eff in the northern and southern Galactic plane.}}
\label{x13co}
\end{figure}
{Figures \ref{x13co} (a) and (b) present the $X_{\rm CO,eff}$ LVDs of the northern and southern Galactic plane, respectively. $X_{\rm CO,eff}$ shows significant variations across the longitude-velocity space.}
\begin{figure}[h]
%\begin{center} 
 \includegraphics[width=8.5cm]{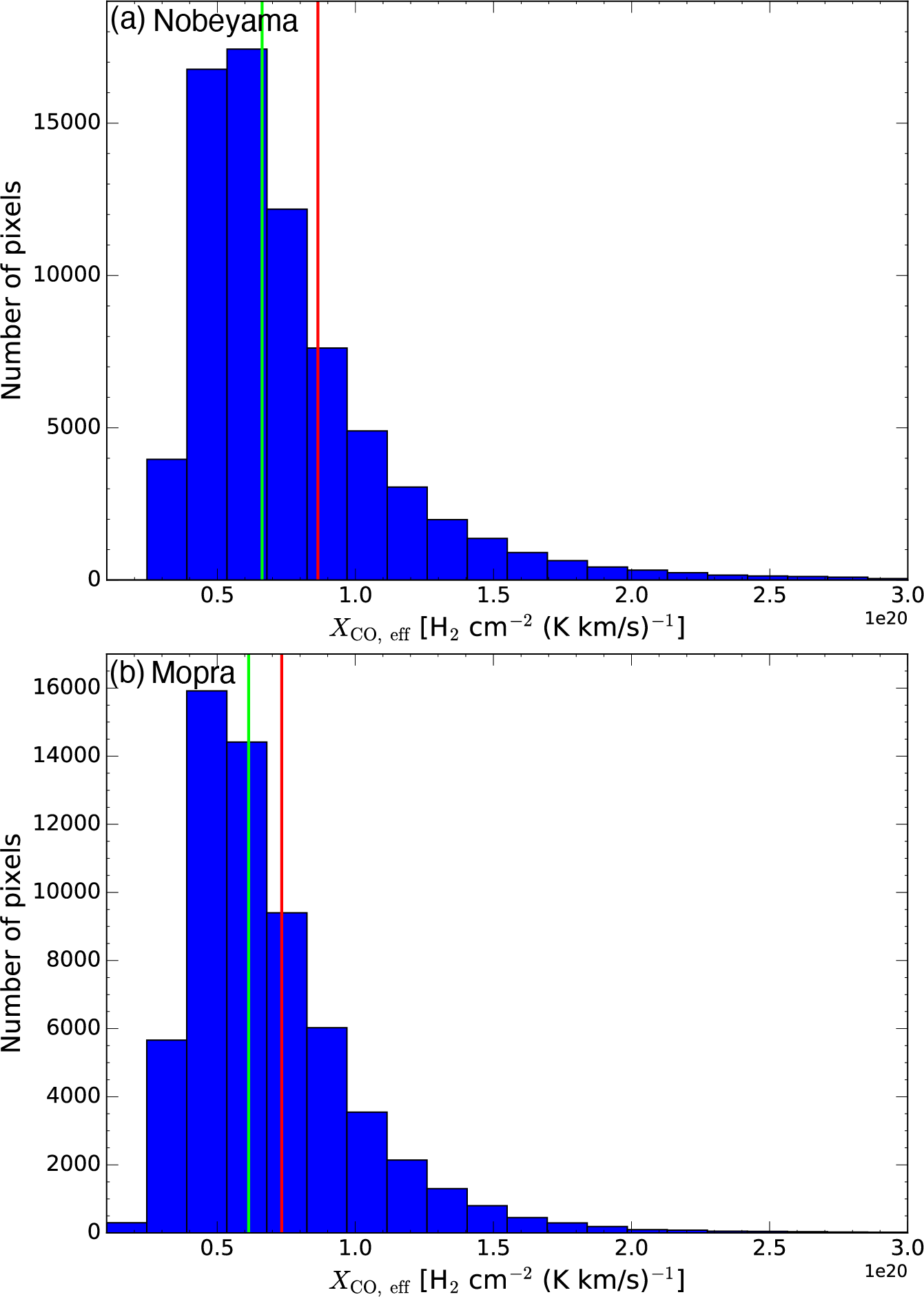}
%\end{center}
\caption{{Histograms of $X_{\rm CO,eff}$ in the (a) northern and (b) southern Galactic plane as shown in Figures \ref{x13co} (a) and (b), respectively. The vertical green and red lines indicate the median and  $^{12}$CO-intensity-weighted mean. The plots show regions where both the $^{12}$CO and $^{13}$CO intensities exceed $5\sigma$. Alt text: Histograms of XCO,eff in the northern and southern Galactic plane}}
\label{histx13co}
\end{figure}
{Figures \ref{histx13co} (a) and (b) show the histograms of $X_{\rm CO,eff}$ on the LVDs obtained by the Nobeyama and Mopra CO survey, respectively. $X_{\rm CO,eff}$ varies from $\sim 3 \times 10^{19}$ cm$^{-2}$ to $\sim 3 \times 10^{20}$ [H$_2$ cm$^{-2}$ (K km s$^{-1}$)$^{-1}$] on the longitude-velocity space. 
{We point out that the derived $X_{\rm CO,eff}$ values per unit velocity do not capture the integrated line width variations that can greatly impact conventional $X_{\rm CO}$ values. }{The $^{12}$CO-intensity-weighted mean values as $<X_{\rm CO,eff}>_{\rm 12CO}$ due to their equivalence after integrating over the LVD can directly compare to the conventional $X_{\rm CO}$ value (see section 3, equation \ref{XCO}, and \ref{XCOeffwmean2}).}
The median, $^{12}$CO-intensity-weighted mean, and standard deviation of $X_{\rm CO,eff}$ for the northern Galactic plane are {$6.62\times 10^{19}, 8.64\times 10^{19},$} and $ {4.00\times 10^{19}}\ {\rm [H_2\ cm^{-2}\ (K\ km\ s^{-1})^{-1}]}$, respectively. 
The median, $^{12}$CO-intensity-weighted mean, and standard deviation of $X_{\rm CO,eff}$ for the southern Galactic plane are ${6.14 \times 10^{19}, 7.33 \times 10^{19}},$ and $ {3.30 \times 10^{19}}\ {\rm [H_2\ cm^{-2}\ (K\ km\ s^{-1})^{-1}]}$, respectively. For the entire inner disk, the median, $^{12}$CO-intensity-weighted mean, and standard deviation are ${6.40 \times 10^{19}, 8.05 \times 10^{19}}, {\rm and }\ {3.71 \times 10^{19}} \ {\rm [H_2\ cm^{-2}\ (K\ km\ s^{-1})^{-1}]}$, respectively. 
%We find that the weighted mean values of $X_{\rm CO,eff}$ are larger than the median values in both the northern and southern Galactic plane. This difference is caused by molecular clouds with large $^{12}$CO brightness temperatures, which tend to have relatively large $X_{\rm CO,eff}$ values and therefore raise the weighted mean value.

The $^{12}$CO-intensity-weighted mean values are approximately {1/3-1/2} of the widely adopted {the mean Galactic disk $X_{\rm CO}$ value} of $2\times10^{20} {\rm [H_2\ cm^{-2}\ (K\ km\ s^{-1})^{-1}]}$ \citep{2013ARA&A..51..207B}.
%Using $X_{\rm CO,eff}$, we can estimate the molecular hydrogen column density per velocity channel estimated from the $^{12}$CO brightness temperature. We suggests that the difference between the conventional $X_{\rm CO}$ factor and $X_{\rm CO,eff}$ mainly reflects the dependence of $X_{\rm CO}$ on the "velocity-integrated" CO intensity.
In our analysis, we assume that the $[{\rm ^{12}CO]/[H_2]}$ abundance ratio is constant throughout the Galactic disk given by the equation (\ref{Cab}). However, previous studies reported that the $[{\rm ^{12}CO]/[H_2]}$ abundance ratio has the variability from $10^{-5}$ to $10^{-4}$ in the Galactic molecular clouds (e.g., \cite{1982ApJ...262..590F,1994ApJ...428L..69L,2013ARA&A..51..207B}). %To evaluate this uncertainty, we derived the radial profiles in the case of $[{\rm ^{12}CO]/[H_2]}=10^{-5}$ using the same procedures (see Appendix 1). 
If the $[^{12}{\rm CO}]/[{\rm H_2]}$ abundance ratio is decreased by one order of magnitude from $10^{-4}$ to $10^{-5}$, the derived $X_{\rm CO,eff}$ increases by one order of magnitude {corresponding to the scaling factor $\alpha=10$ (equations \ref{Cab2},\ref{SCD13L}, and \ref{XCOeff})}. 
Consequently, the difference between {$<X_{\rm CO,eff}>_{\rm 12CO}$} and {the mean Galactic disk $X_{\rm CO}$ value} of $2\times 10^{20} {\rm [H_2\ cm^{-2}\ (K\ km\ s^{-1})^{-1}]}$ might be caused  by the adopted $[{\rm ^{12}CO]/[H_2]}$ abundance ratio. 
We point out that our adopted abundance ratio does not change the difference in the relative variability of $X_{\rm CO,eff}$ on the LVDs. 
The $^{13}$CO LTE-based effective conversion factor $X_{\rm CO,eff}$ is not spatially uniform within the molecular gas traced in the inner Galactic disk. Its variation is {correlated with $\tau_{\rm 13}$, $R_{\rm GC}$.}
Because $X_{\rm CO,eff}$ is derived from the $^{13}$CO LTE column-density calculation, part of the observed correlations with $T_{\rm ex}$ and $\tau_{\rm 13}$ might arise from the functional dependence of the adopted LTE formulation.
Therefore, we note that the robust result is the spatial variation of the effective conversion factor, rather than the absolute value of  $X_{\rm CO,eff}$.

%Consequently, the absolute value of $X_{\rm CO,eff}$ is influenced by the adopted $[{\rm ^{12}CO]/[H_2]}$ abundance ratio ($Z(\rm CO)$), while the relative variability of $X_{\rm CO,eff}$ is independent of the abundance ratio. We point out that our adopted $Z(\rm CO)$ does not change the difference in $X_{\rm CO,eff}$ on the LVDs.

%{In addition, to confirm the beam-dilution effect in the LTE analysis, we performed the same analysis using Gaussian-smoothed LVDs with beam sizes three times larger than the original spatial resolution data of Nobeyama and Mopra data (see Appendex 2). A linear fitting parameters to the radial profile yields $a = 9.45 \times 10^{18}$ and $b = 1.64 \times 10^{20}$ for the Nobeyama data, and $a = 1.02 \times 10^{19}$ and $b = 1.56 \times 10^{20}$ for the Mopra data (Figure \ref{xcosmrad}). These values agree with those derived from the original-resolution data within a factor of 1.3 (30\%).}

%{Our analysis shows that the observed increase in $X_{\rm CO,eff}$ with galactocentric distance is insensitive to both the adopted ${\rm [^{12}CO]/[H_2]}$ abundance ratio and the spatial resolution.}
%The values have been discussed in the Milky Way and Local Group galaxies, and their dependence on metallicity has been suggested .\citet{2023ApJ...954..198M}

%\section{{Possible uncertainties}}
%\label{uncertain}

%\subsection{{CO and H$_2$ abundance ratio}}

%\section{{Beam-dilution effects}}

%%%%%%%%%%%%%%%%%%%%%%%%%%%%%%%%%%%%%%%%%%%%%%%%%%%%%
\section{Summary}
%%%%%%%%%%%%%%%%%%%%%%%%%%%%%%%%%%%%%%%%%%%%%%%%%%%%%%
We investigate properties of the effective CO-to-H$_2$ conversion factor ($X_{\rm CO,eff}$) for the northern and southern Galactic plane using archival $^{12}$CO and $^{13}$CO survey data obtained with the Nobeyama 45-m and Mopra 22-m telescopes.
$X_{\rm CO,eff}$ shows substantial scatter with respect to $T_{\rm ex}$, showing a positive correlation with $\tau_{\rm 13}$. {The observed correlations with $\tau_{\rm 13}$ might arise from the functional dependence of the adopted LTE assumption because $X_{\rm CO,eff}$ is derived from the $^{13}$CO LTE column-density calculation. }
{The median, $^{12}$CO-intensity-weighted mean, and standard deviation of $X_{\rm CO,eff}$ in the inner Galactic disk are ${6.40 \times 10^{19}, 8.05 \times 10^{19}}, {\rm and }\ {3.71 \times 10^{19}} \ {\rm [H_2\ cm^{-2}\ (K\ km\ s^{-1})^{-1}]}$.}
{The difference between {$<X_{\rm CO,eff}>_{\rm 12CO}$} and {the mean Galactic disk $X_{\rm CO}$ value} of $2\times 10^{20} {\rm [H_2\ cm^{-2}\ (K\ km\ s^{-1})^{-1}]}$ might be caused  by the adopted $[{\rm ^{12}CO]/[H_2]}$ abundance ratio of $1.1\times 10^{-4}$ corresponding to the scaling factor $\alpha = 1$. }
We suggest that adopting a constant $X_{\rm CO}$ factor in molecular clouds might not accurately represent the molecular gas column density throughout a molecular cloud.
{Beyond the limitations of the LTE assumption identified in this study, a comprehensive non-LTE analysis of the entire Galactic disk with more isotopologue lines would be important to obtain more accurate determinations of the $X_{\rm CO}$ value in the future.}

\section*{Acknowledgements}
{We are grateful to the anonymous referee for carefully reading our manuscript and giving us constructive suggestions, which greatly improved this paper.}

We utilized the Python software package for astronomy \citep{2013A&A...558A..33A,2018AJ....156..123A},
NumPy \citep{2011CSE....13b..22V}, Matplotlib \citep{2007CSE.....9...90H},{MIRIAD \citep{1995ASPC...77..433S}},IPython \citep{2007CSE.....9c..21P}, and APLpy \citep{2012ascl.soft08017R}. 

The authors would like to thank the FUGIN and Local spur CO survey project members for the CO data observed by the Nobeyama 45-m telescope. The Nobeyama 45-m radio telescope is operated by the Nobeyama Radio Observatory.
The FUGIN CO data were retrieved from the JVO portal (\url{http://jvo.nao.ac.jp/portal}) operated by ADC/NAOJ.
The authors thank Dr. Michael Burton of the University of New South Wales and the Armagh Observatory and Planetarium for the archival CO survey data with Mopra. 
We also thank Dr. Graeme Wong for kindly supporting remote observations from Nagoya University.
The Mopra radio telescope is part of the Australia Telescope National Facility, which is funded by the Australian Government for operation as a National Facility managed by CSIRO. The University of New South Wales Digital Filter Bank used for the observations with the Mopra Telescope was provided with support from the Australian Research Council.
This work was supported by Grants-in-Aid for Scientific Research (KAKENHI) from the Japan Society for the Promotion of Science (JSPS), Grant Number JP26H00175.
The authors used OpenAI's ChatGPT solely for grammar checking and language refinement of the manuscript.
{}  


\begin{thebibliography}{}  
% Xco in galaxies
\bibitem[Arimoto et al.(1996)]{1996PASJ...48..275A} Arimoto, N., Sofue, Y., \& Tsujimoto, T.\ 1996, \pasj, 48, 275. doi:10.1093/pasj/48.2.275
% astropy
\bibitem[Astropy Collaboration et al.(2013)]{2013A&A...558A..33A} Astropy Collaboration, Robitaille, T.~P., Tollerud, E.~J., et al.\ 2013, \aap, 558, A33
\bibitem[Astropy Collaboration et al.(2018)]{2018AJ....156..123A} Astropy Collaboration, Price-Whelan, A.~M., Sip{\H{o}}cz, B.~M., et al.\ 2018, \aj, 156, 123
% gamma ray
\bibitem[Bloemen et al.(1986)]{1986A&A...154...25B} Bloemen, J.~B.~G.~M., Strong, A.~W., Mayer-Hasselwander, H.~A., et al.\ 1986, \aap, 154, 25. 

% XCO review
\bibitem[Bolatto et al.(2013)]{2013ARA&A..51..207B} Bolatto, A.~D., Wolfire, M., \& Leroy, A.~K.\ 2013, \araa, 51, 207. doi:10.1146/annurev-astro-082812-140944
%Mopra CO survey
\bibitem[Braiding et al.(2015)]{2015PASA...32...20B} Braiding, C., Burton, M.~G., Blackwell, R., et al.\ 2015, PASA, 32, e020. doi:10.1017/pasa.2015.20
\bibitem[Braiding et al.(2018)]{2018PASA...35...29B} Braiding, C., Wong, G.~F., Maxted, N.~I., et al.\ 2018, PASA, 35, e029. doi:10.1017/pasa.2018.18
%Mopra CO survey
\bibitem[Burton et al.(2013)]{2013PASA...30...44B} Burton, M.~G., Braiding, C., Glueck, C., et al.\ 2013, PASA, 30, e044. doi:10.1017/pasa.2013.22

% Mopra DR4
\bibitem[Cubuk et al.(2023)]{2023PASA...40...47C} Cubuk, K.~O., Burton, M.~G., Braiding, C., et al.\ 2023, PASA, 40, e047. doi:10.1017/pasa.2023.44
\bibitem[Dame et al.(2001)]{2001ApJ...547..792D} Dame, T.~M., Hartmann, D., \& Thaddeus, P.\ 2001, \apj, 547, 2, 792. doi:10.1086/318388
% Y13CO dark cloud
%\bibitem[Dickman(1978)]{1978ApJS...37..407D} Dickman, R.~L.\ 1978, \apjs, 37, 407. doi:10.1086/190535]
%non-LTE analysis Xco
\bibitem[den Brok et al.(2025)]{2025AJ....169...18D} {den Brok, J., Jim{\'e}nez-Donaire, M.~J., Leroy, A., et al.\ 2025, \aj, 169, 1, 18. doi:10.3847/1538-3881/ad888a}
\bibitem[Frerking et al.(1982)]{1982ApJ...262..590F} {Frerking, M.~A., Langer, W.~D., \& Wilson, R.~W.\ 1982, \apj, 262, 590. doi:10.1086/160451}
%FUGIN W51A
\bibitem[Fujita et al.(2021)]{2021PASJ...73S.172F} Fujita, S., Torii, K., Kuno, N., et al.\ 2021, \pasj, 73, S172. doi:10.1093/pasj/psz028
%AI Milky Way
\bibitem[Fujita et al.(2023)]{2023PASJ...75..279F} Fujita, S., Ito, A.~M., Miyamoto, Y., et al.\ 2023, \pasj, 75, 279. doi:10.1093/pasj/psac104
\bibitem[Genovali et al.(2013)]{2013A&A...554A.132G} Genovali, K., Lemasle, B., Bono, G., et al.\ 2013, \aap, 554, A132. doi:10.1051/0004-6361/201321650
%The Environmental Dependence of the XCO Conversion Factor
\bibitem[Gong et al.(2020)]{2020ApJ...903..142G} {Gong, M., Ostriker, E.~C., Kim, C.-G., et al.\ 2020, \apj, 903, 2, 142. doi:10.3847/1538-4357/abbdab}
% R0 orbital motion S2
\bibitem[GRAVITY Collaboration et al.(2019)]{2019A&A...625L..10G} GRAVITY Collaboration, Abuter, R., Amorim, A., et al.\ 2019, \aap, 625, L10. doi:10.1051/0004-6361/201935656
\bibitem[Hayashi et al.(2019)]{2019ApJ...878..131H} Hayashi, K., Okamoto, R., Yamamoto, H., et al.\ 2019, \apj, 878, 2, 131. doi:10.3847/1538-4357/ab2051
%non-LTE Xco
\bibitem[He et al.(2024)]{2024ApJ...971..176H} {He, H., Wilson, C.~D., Sun, J., et al.\ 2024, \apj, 971, 2, 176. doi:10.3847/1538-4357/ad5544}
\bibitem[Hunter(2007)]{2007CSE.....9...90H} Hunter, J.~D.\ 2007, Computing in Science and Engineering, 9, 90
%M16
\bibitem[Indebetouw et al.(2007)]{2007ApJ...666..321I} {Indebetouw, R., Robitaille, T.~P., Whitney, B.~A., et al.\ 2007, \apj, 666, 1, 321. doi:10.1086/520316}
%non-LTE analysis Xco CMZ
%\bibitem[Israel(2020)]{2020A&A...635A.131I} {Israel, F.~P.\ 2020, \aap, 635, A131. doi:10.1051/0004-6361/201834198}

%ACA correlator SAM45
\bibitem[Kamazaki et al.(2012)]{2012PASJ...64...29K} Kamazaki, T., Okumura, S.~K., Chikada, Y., et al.\ 2012, \pasj, 64, 29. doi:10.1093/pasj/64.2.29
%SAM45
\bibitem[Kuno et al.(2011)]{Proc..2011} Kuno, N., et al. 2011, in Proc. 2011 XXXth URSI General Assembly
and Scientific Symposium (New York: IEEE), 3670 \footnote{\url{http://ieeexplore.ieee.org/xpl/articleDetails.jsp?arnumber=6051296}}
%W43
\bibitem[Kohno et al.(2021)]{2021PASJ...73S.129K} {Kohno, M., Tachihara, K., Torii, K., et al.\ 2021, \pasj, 73, S129. doi:10.1093/pasj/psaa015}
%Local spur
\bibitem[Kohno et al.(2022)]{2022PASJ...74...24K} Kohno, M., Nishimura, A., Fujita, S., et al.\ 2022, \pasj, 74, 1, 24. doi:10.1093/pasj/psab107
% FUGIN XCO paper II
\bibitem[Kohno \& Sofue(2024a)]{2024MNRAS.527.9290K} Kohno, M. \& Sofue, Y.\ 2024a, \mnras, 527, 9290. doi:10.1093/mnras/stad3648
% FUGIN XCO paper III
\bibitem[Kohno \& Sofue(2024b)]{2024PASJ...76..579K} Kohno, M. \& Sofue, Y.\ 2024b, \pasj, 76, 4, 579. doi:10.1093/pasj/psae033
%12CO/H2 ratio
\bibitem[Lacy et al.(1994)]{1994ApJ...428L..69L} {Lacy, J.~H., Knacke, R., Geballe, T.~R., et al.\ 1994, \apjl, 428, L69. doi:10.1086/187395}
%Mopra efficiency
\bibitem[Ladd et al.(2005)]{2005PASA...22...62L} Ladd, N., Purcell, C., Wong, T., et al.\ 2005, PASA, 22, 62. doi:10.1071/AS04068
\bibitem[Langer et al.(1989)]{1989ApJ...337..355L} Langer, W.~D., Wilson, R.~W., Goldsmith, P.~F., et al.\ 1989, \apj, 337, 355. doi:10.1086/167108
\bibitem[Lee et al.(2014)]{2014ApJ...784...80L} Lee, M.-Y., Stanimirovi{\'c}, S., Wolfire, M.~G., et al.\ 2014, \apj, 784, 1, 80. doi:10.1088/0004-637X/784/1/80
\bibitem[Leroy et al.(2011)]{2011ApJ...737...12L} Leroy, A.~K., Bolatto, A., Gordon, K., et al.\ 2011, \apj, 737, 1, 12. doi:10.1088/0004-637X/737/1/12
\bibitem[Liszt et al.(2010)]{2010A&A...518A..45L} Liszt, H.~S., Pety, J., \& Lucas, R.\ 2010, \aap, 518, A45. doi:10.1051/0004-6361/201014510
% Milky Way Metallisity
\bibitem[Matsunaga et al.(2023)]{2023ApJ...954..198M} Matsunaga, N., Taniguchi, D., Elgueta, S.~S., et al.\ 2023, \apj, 954, 2, 198. doi:10.3847/1538-4357/aced93
%12C/13C ratio
\bibitem[Milam et al.(2005)]{2005ApJ...634.1126M} Milam, S.~N., Savage, C., Brewster, M.~A., et al.\ 2005, \apj, 634, 2, 1126. doi:10.1086/497123
%FOREST receiver 
\bibitem[Minamidani et al.(2016)]{2016SPIE.9914E..1ZM} Minamidani, T., Nishimura, A., Miyamoto, Y., et al.\ 2016, \procspie, 99141Z
%FOREST
\bibitem[Nakajima et al.(2019)]{2019PASJ...71S..17N} Nakajima, T., Inoue, H., Fujii, Y., et al.\ 2019, \pasj, 71, S17
%general Xco
\bibitem[Narayanan et al.(2012)]{2012MNRAS.421.3127N} {Narayanan, D., Krumholz, M.~R., Ostriker, E.~C., et al.\ 2012, \mnras, 421, 4, 3127. doi:10.1111/j.1365-2966.2012.20536.x}
%non-LTE orion MC
\bibitem[Nishimura et al.(2015)]{2015ApJS..216...18N} {Nishimura, A., Tokuda, K., Kimura, K., et al.\ 2015, \apjs, 216, 1, 18. doi:10.1088/0067-0049/216/1/18}
%W43
\bibitem[Nguyen Luong et al.(2011)]{2011A&A...529A..41N} {Nguyen Luong, Q., Motte, F., Schuller, F., et al.\ 2011, \aap, 529, A41. doi:10.1051/0004-6361/201016271}
%M16
\bibitem[Nishimura et al.(2021)]{2021PASJ...73S.285N} {Nishimura, A., Fujita, S., Kohno, M., et al.\ 2021, \pasj, 73, S285. doi:10.1093/pasj/psaa083}
\bibitem[Ohno et al.(2023)]{2023ApJ...949...63O} Ohno, T., Tokuda, K., Konishi, A., et al.\ 2023, \apj, 949, 2, 63. doi:10.3847/1538-4357/accadb
\bibitem[Okamoto et al.(2017)]{2017ApJ...838..132O} Okamoto, R., Yamamoto, H., Tachihara, K., et al.\ 2017, \apj, 838, 2, 132. doi:10.3847/1538-4357/aa6747
%Xco LIRGs
\bibitem[Papadopoulos et al.(2012)]{2012ApJ...751...10P} {Papadopoulos, P.~P., van der Werf, P., Xilouris, E., et al.\ 2012, \apj, 751, 1, 10. doi:10.1088/0004-637X/751/1/10}
\bibitem[Perez, \& Granger(2007)]{2007CSE.....9c..21P} Perez, F., \& Granger, B.~E.\ 2007, Computing in Science and Engineering, 9, 21

%13CO LTE
\bibitem[Pineda et al.(2008)]{2008ApJ...679..481P} Pineda, J.~E., Caselli, P., \& Goodman, A.~A.\ 2008, \apj, 679, 1, 481. doi:10.1086/586883
%12CO/H2 ratio
\bibitem[Pineda et al.(2010)]{2010ApJ...721..686P} Pineda, J.~L., Goldsmith, P.~F., Chapman, N., et al.\ 2010, \apj, 721, 1, 686. doi:10.1088/0004-637X/721/1/686
\bibitem[Planck Collaboration et al.(2011)]{2011A&A...536A..19P} Planck Collaboration, Ade, P.~A.~R., Aghanim, N., et al.\ 2011, \aap, 536, A19. doi:10.1051/0004-6361/201116479

\bibitem[Remy et al.(2017)]{2017A&A...601A..78R} Remy, Q., Grenier, I.~A., Marshall, D.~J., et al.\ 2017, \aap, 601, A78. doi:10.1051/0004-6361/201629632
%VLBA astrometry
\bibitem[Reid et al.(2019)]{2019ApJ...885..131R} Reid, M.~J., Menten, K.~M., Brunthaler, A., et al.\ 2019, \apj, 885, 2, 131. doi:10.3847/1538-4357/ab4a11

\bibitem[Robitaille \& Bressert(2012)]{2012ascl.soft08017R} Robitaille, T., \& Bressert, E.\ 2012, APLpy: Astronomical Plotting Library in Python, ascl:1208.017
\bibitem[Sandstrom et al.(2013)]{2013ApJ...777....5S} Sandstrom, K.~M., Leroy, A.~K., Walter, F., et al.\ 2013, \apj, 777, 1, 5. doi:10.1088/0004-637X/777/1/5
%MIRIAD
\bibitem[Sault et al.(1995)]{1995ASPC...77..433S} {Sault, R.~J., Teuben, P.~J., \& Wright, M.~C.~H.\ 1995, Astronomical Data Analysis Software and Systems IV, 77, 433. doi:10.48550/arXiv.astro-ph/0612759}
% NRO OTF
\bibitem[Sawada et al.(2008)]{2008PASJ...60..445S} Sawada, T., Ikeda, N., Sunada, K., et al.\ 2008, \pasj, 60, 445. doi:10.1093/pasj/60.3.445
%solar motion
\bibitem[Sch{\"o}nrich et al.(2010)]{2010MNRAS.403.1829S} Sch{\"o}nrich, R., Binney, J., \& Dehnen, W.\ 2010, \mnras, 403, 4, 1829. doi:10.1111/j.1365-2966.2010.16253.x
%Xco virial method
\bibitem[Scoville et al.(1987)]{1987ApJS...63..821S} Scoville, N.~Z., Yun, M.~S., Clemens, D.~P., et al.\ 1987, \apjs, 63, 821. doi:10.1086/191185
%Xco virial method
\bibitem[Solomon et al.(1987)]{1987ApJ...319..730S} Solomon, P.~M., Rivolo, A.~R., Barrett, J., et al.\ 1987, \apj, 319, 730. doi:10.1086/165493
% X-ray
\bibitem[Sofue \& Kataoka(2016)]{2016PASJ...68L...8S} Sofue, Y. \& Kataoka, J.\ 2016, \pasj, 68, 3, L8. doi:10.1093/pasj/psw038
%W43
\bibitem[Sofue et al.(2019)]{2019PASJ...71S...1S} {Sofue, Y., Kohno, M., Torii, K., et al.\ 2019, \pasj, 71, S1. doi:10.1093/pasj/psy094}
%M16
\bibitem[Sofue(2020)]{2020MNRAS.492.5966S} {Sofue, Y.\ 2020, \mnras, 492, 4, 5966. doi:10.1093/mnras/staa226}
% XCO paper I
\bibitem[Sofue \& Kohno(2020)]{2020MNRAS.497.1851S} Sofue, Y. \& Kohno, M.\ 2020, \mnras, 497, 1851. doi:10.1093/mnras/staa2056
% inner rotation curve
\bibitem[Sofue \& Kohno(2025)]{2025PASJ...77.1335S} Sofue, Y. \& Kohno, M.\ 2025, \pasj, 77, 6, 1335. doi:10.1093/pasj/psaf114

% nobeyama GC CO survey
%\bibitem[Tokuyama et al.(2019)]{2019PASJ...71S..19T} Tokuyama, S., Oka, T., Takekawa, S., et al.\ 2019, \pasj, 71, S19
%non-LTE Xco
\bibitem[Teng et al.(2023)]{2023ApJ...950..119T} {Teng, Y.-H., Sandstrom, K.~M., Sun, J., et al.\ 2023, \apj, 950, 2, 119. doi:10.3847/1538-4357/accb86}
%star formation Xco
\bibitem[Teng et al.(2024)]{2024ApJ...961...42T} {Teng, Y.-H., Chiang, I.-D., Sandstrom, K.~M., et al.\ 2024, \apj, 961, 1, 42. doi:10.3847/1538-4357/ad10ae}
% FUGIN survey
\bibitem[Torii et al.(2019)]{2019PASJ...71S...2T} Torii, K., Fujita, S., Nishimura, A., et al.\ 2019, \pasj, 71, S2
\bibitem[Umemoto et al.(2017)]{2017PASJ...69...78U} Umemoto, T., Minamidani, T., Kuno, N., et al.\ 2017, \pasj, 69, 78
\bibitem[van der Walt et al.(2011)]{2011CSE....13b..22V} van der Walt, S., Colbert, S.~C., \& Varoquaux, G.\ 2011, Computing in Science and Engineering, 13, 22
%galactic constance
\bibitem[VERA Collaboration et al.(2020)]{2020PASJ...72...50V} VERA Collaboration, Hirota, T., Nagayama, T., et al.\ 2020, \pasj, 72, 50. doi:10.1093/pasj/psaa018
%\bibitem[Yoda et al.(2010)]{2010PASJ...62.1277Y} Yoda, T., Handa, T., Kohno, K., et al.\ 2010, \pasj, 62, 1277. doi:10.1093/pasj/62.5.1277
\end{thebibliography}
\end{document}